\documentclass[11pt,a4paper]{article}
\usepackage[T1]{fontenc}
\usepackage{lmodern}
\usepackage{microtype}
\usepackage[margin=2.5cm]{geometry}
\usepackage[english]{babel}
\usepackage{authblk}
\usepackage[numbers,sort&compress]{natbib}
\usepackage{caption}
\usepackage{etoolbox}
\AtBeginEnvironment{table}{\small}
\usepackage{amsmath,amssymb}
\usepackage{booktabs}
\usepackage{colortbl}
\newcommand{\cgood}{\cellcolor{green!25}}
\newcommand{\cbad}{\cellcolor{red!25}}
\usepackage{graphicx}
\usepackage{circuitikz}
\usepackage{siunitx}
\usepackage{placeins}
\usepackage[acronym,toc]{glossaries}
\glsdisablehyper
\newacronym{ard}{ARD}{automatic relevance determination}
\newacronym{bspzs}{BSPZS}{bifurcation-stable pole--zero surrogate}
\newacronym{emc}{EMC}{electromagnetic compatibility}
\newacronym{uq}{UQ}{uncertainty quantification}
\newacronym{emi}{EMI}{electromagnetic interference}
\newacronym{esl}{ESL}{equivalent series inductance}
\newacronym{esr}{ESR}{equivalent series resistance}
\newacronym{fsv}{FSV}{Feature Selective Validation}
\newacronym{gp}{GP}{gaussian process}
\newacronym{hdbscan}{HDBSCAN}{Hierarchical density-based spatial clustering of applications with noise}
\newacronym{qoi}{QoI}{quantity of interest}
\newacronym{rmse}{RMSE}{root-mean-square error}
\newacronym{vf}{VF}{vector fitting}
\newacronym{wbk}{WBK}{wideband Kriging}

\usetikzlibrary{positioning,arrows.meta,calc}

\graphicspath{{figures/}}

\newcommand{\fn}{f_{\mathrm{n}}}

\newcommand{\jj}{\mathrm{j}}
\newcommand{\Real}{\operatorname{Re}}
\newcommand{\Imag}{\operatorname{Im}}
\newcommand{\bx}{\boldsymbol{x}}

\newcommand{\bmu}{\boldsymbol{\mu}}

\usepackage[hidelinks]{hyperref}
\hypersetup{pdftitle={Bifurcation-Stable Pole-Zero Surrogate Modeling of Resonant Electromagnetic Systems using Vector Fitting and Gaussian Process Regression},pdfauthor={Julian Otto, Moritz von Tresckow, Andreas Klaedtke, Yvonne Späck-Leigsnering}}

\title{Bifurcation-Stable Pole-Zero Surrogate Modeling of Resonant Electromagnetic Systems using Vector Fitting and Gaussian Process Regression}

\author[1]{Julian Otto}
\author[1]{Moritz von Tresckow}
\author[2]{Andreas Klaedtke\thanks{Correspondence: Andreas Klaedtke, Robert Bosch GmbH, Robert-Bosch-Campus 1, 71272 Renningen, Germany. \href{mailto:andreas.klaedtke@de.bosch.com}{andreas.klaedtke@de.bosch.com}}}
\author[1]{Yvonne Späck-Leigsnering}
\affil[1]{Institute for Accelerator Science and Electromagnetic Fields (TEMF), Technical University of Darmstadt, Darmstadt, Germany}
\affil[2]{Corporate Sector Research, Robert Bosch GmbH, Stuttgart, Germany}
\date{}

\begin{document}
\glsunset{esl}\glsunset{esr}\glsunset{rmse}%
\maketitle

\begin{abstract}
The electromagnetic compatibility of electronic systems and their electromagnetic interference (EMI) filters is typically assessed over a broad frequency range spanning several decades.
Surrogate models trained on a moderate number of expensive high-fidelity simulations accelerate the design of such systems.
However, surrogates that regress the frequency response point by point are inaccurate at resonances and anti-resonances, especially when these shift with the design parameters.
Regressing poles and residues after vector fitting restores smoothness, but existing pole-residue coefficient surrogates have two weaknesses:
anti-resonances emerge from a numerically fragile cancellation of large terms, and regressing the real and imaginary parts of the poles fails at the bifurcation where an oscillating mode becomes overdamped and its complex-conjugate pole pair splits into two real poles.
The proposed bifurcation-stable pole--zero surrogate addresses both:
it regresses explicit zeros, thereby avoiding the cancellation, and represents each pair of poles or zeros by its natural frequency and damping ratio, which remain smooth through the bifurcation.
Gaussian process regression predicts these quantities and provides credible bands for uncertainty quantification.
The approach is demonstrated with an EMI filter model with nine design parameters and compared with a polynomial coefficient surrogate, a pole--residue coefficient surrogate, and Wideband Kriging.
Trained on the same data, it achieves the lowest error of all models.
With only 32 training samples, its median RMSE is lower than that of every reference trained on 2048 samples.
\end{abstract}


\section{Introduction}
\label{chap:introduction}

Potential \gls{emc} risks of electronic systems and their components, such as \gls{emi} filters, have to be assessed by simulation as early as possible in the design process to enable first-time-right designs~\cite{hansen_barchanski_26}.
Accounting for design variations and component uncertainties requires statistical analyses such as \gls{uq} and sensitivity studies rather than single nominal simulations.
High-fidelity three-dimensional field solvers are accurate but computationally expensive.
Moreover, the number of simulations required to cover the design space grows rapidly with the number of parameters, known as curse of dimensionality \cite{fernandez2020curse}, which renders extensive parameter studies computationally prohibitive \cite{gsoels2026achieving}.

Surrogate models trained on a moderate number of simulated frequency responses predict the response of a design in milliseconds and thus make statistical analyses and optimization affordable \cite{klaedtke2026pole,rezende2024wideband}.
They must reproduce the frequency response over several decades, in particular its resonances and anti-resonances:
When a parameter-dependent resonance or anti-resonance sweeps past a fixed frequency, the response at that frequency can change by tens of decibels.
Established surrogates regress the response directly, either separately at each frequency or with the frequency as an additional input, using \gls{gp} models such as \gls{wbk} \cite{rezende2024wideband} or polynomial chaos expansions \cite{yaghoubi2017sparse}.
They thereby assume that the response at a fixed frequency varies smoothly with the design parameters.
This assumption is violated near resonances and anti-resonances, which these models consequently smear out or shift, and their errors concentrate there.
The accuracy of a surrogate therefore depends less on the regression model than on how smoothly its regression targets vary with the design parameters.

Instead of regressing the response itself, physical insight can be used to choose regression targets that vary as smoothly as possible, while the regression remains data-driven.
If the response is well described by a rational function of fixed order, a rational model can be fitted to each training response, and its parameters can be regressed as functions of the design parameters.
These parameters are expected to vary smoothly with the design parameters, even where the response at a fixed frequency does not.
Neural networks have been used to predict either the numerator and denominator coefficients \cite{cao2009new} or the poles and residues \cite{feng2016parametric} of such rational models.
The multi-coefficient surrogate of Gsoels et al.\ \cite{gsoels2025frequency}, referred to as the polynomial coefficient surrogate in the following, regresses the numerator and denominator coefficients with \gls{gp} models.
It is highly sensitive to the polynomial orders, which have to be specified before training.
Too low an order cannot represent all resonances, whereas too high an order overparameterizes the model and introduces spurious poles and zeros.
Moreover, the roots depend in an ill-conditioned way on high-order polynomial coefficients.

Poles and residues are numerically better conditioned regression targets than polynomial coefficients.
However, \gls{vf} \cite{gustavsen1999rational,gustavsen2006improving,deschrijver2007advancements} fits each training response independently, so there is no inherent correspondence between the poles of different samples.
Sorting the poles by resonance frequency fails where two resonances cross, because the poles then swap their identities and the regression targets become non-smooth.
The problem is aggravated by the finite frequency band: as the design parameters change, resonances can enter or leave the band, so the number of poles required within it, as well as their locations and ordering, varies from sample to sample.
Pole tracking and matching methods establish this correspondence explicitly \cite{feng2016parametric,feng2017parametric,yue2019reduced,nobile2021nonintrusive}.
Parametric macromodels avoid it by identifying a single rational model with parameter-dependent coefficients \cite{deschrijver2008robust,triverio2009parameterized,ferranti2012parametric,grivettalocia2017perturbation}, but they typically require structured parameter samples and scale poorly to many design parameters.

In our previous work \cite{klaedtke2026pole}, we proposed a pole-residue coefficient surrogate that establishes the correspondence between samples by jointly clustering the poles and residues of all training responses.
Each cluster thus represents one pole-residue pair across the design space, and a surrogate model is trained for each cluster.
Unlike pole tracking, this approach requires neither an ordered sequence of designs nor manual intervention.
However, it has two weaknesses:
\begin{itemize}
    \item \textbf{Anti-resonances:}
    In the pole-residue representation, an anti-resonance arises from the near-cancellation of large terms in the partial-fraction sum and, unlike a resonance, is not governed by a single dominant pole.
    It depends on the relative positions of several poles in the complex plane and on the magnitudes and phases of their residues.
    Small relative errors in these large terms translate into large relative errors in their small difference.
    The surrogate models must therefore predict the poles and residues with very high relative accuracy; otherwise, anti-resonances become overdamped, shifted, or lost.

    \item \textbf{Pole bifurcations:}
    Regressing the real and imaginary parts of a complex-conjugate pole pair fails where the pair becomes overdamped.
    At this bifurcation point the imaginary part diverges to zero and the common real part splits into two distinct real poles (see Fig.~\ref{fig:bifurcation}).
    This violates the smoothness assumptions of the regressors.
    Moreover, a fixed cluster structure cannot represent the change from one complex-conjugate pair to two real poles.
\end{itemize}

In this work, we propose the \gls{bspzs}, which builds on our pole--residue coefficient surrogate \cite{klaedtke2026pole} and addresses both weaknesses.
First, it represents the response by its poles and zeros, so that each anti-resonance is governed directly by a zero rather than by the near-cancellation of several partial-fraction terms.
Second, it factorizes numerator and denominator into second-order sections and regresses the physically meaningful natural frequency and damping ratio of each section.
Being smooth functions of the section's polynomial coefficients, these quantities remain smooth through the bifurcation, which merely corresponds to the damping ratio passing through critical damping.
The \gls{bspzs} thus combines the strengths of both rational surrogates:
like the polynomial coefficient surrogate \cite{gsoels2025frequency}, it represents the zeros in its regression targets, but explicitly rather than implicitly through the numerator coefficients, and its targets remain smooth where a pole pair bifurcates;
like the pole--residue coefficient surrogate, it regresses only low-order, well-conditioned quantities that are matched across the training samples by clustering.
\gls{gp} regression predicts these quantities and provides credible bands for uncertainty quantification.

The \gls{bspzs} is validated on a circuit model of an \gls{emi} filter with nine design parameters, which has already been used in \cite{gsoels2025frequency}.
Although this model is cheap to evaluate, it is well suited for this study:
it permits a direct comparison with the results reported there, its overdamped modes can be predicted and deliberately provoked, and its low cost allows extensive convergence studies.
Since the \gls{bspzs} only uses sampled frequency responses, it applies equally to responses from three-dimensional field solvers.
We compare our proposed surrogate with a polynomial coefficient surrogate \cite{gsoels2025frequency}, a pole--residue coefficient surrogate \cite{klaedtke2026pole}, and \gls{wbk} \cite{rezende2024wideband}.

The paper is organized as follows.
Section~\ref{chap:test_case} introduces the \gls{emi} filter model,  Section~\ref{chap:pole_zero} derives the \gls{bspzs}, and
Section~\ref{chap:results} compares it with the reference surrogates and presents a stepwise study of the two extensions as well as a convergence study.
Section~\ref{chap:conclusion} concludes the paper.
\section{\gls{emi} filter test case}
\label{chap:test_case}
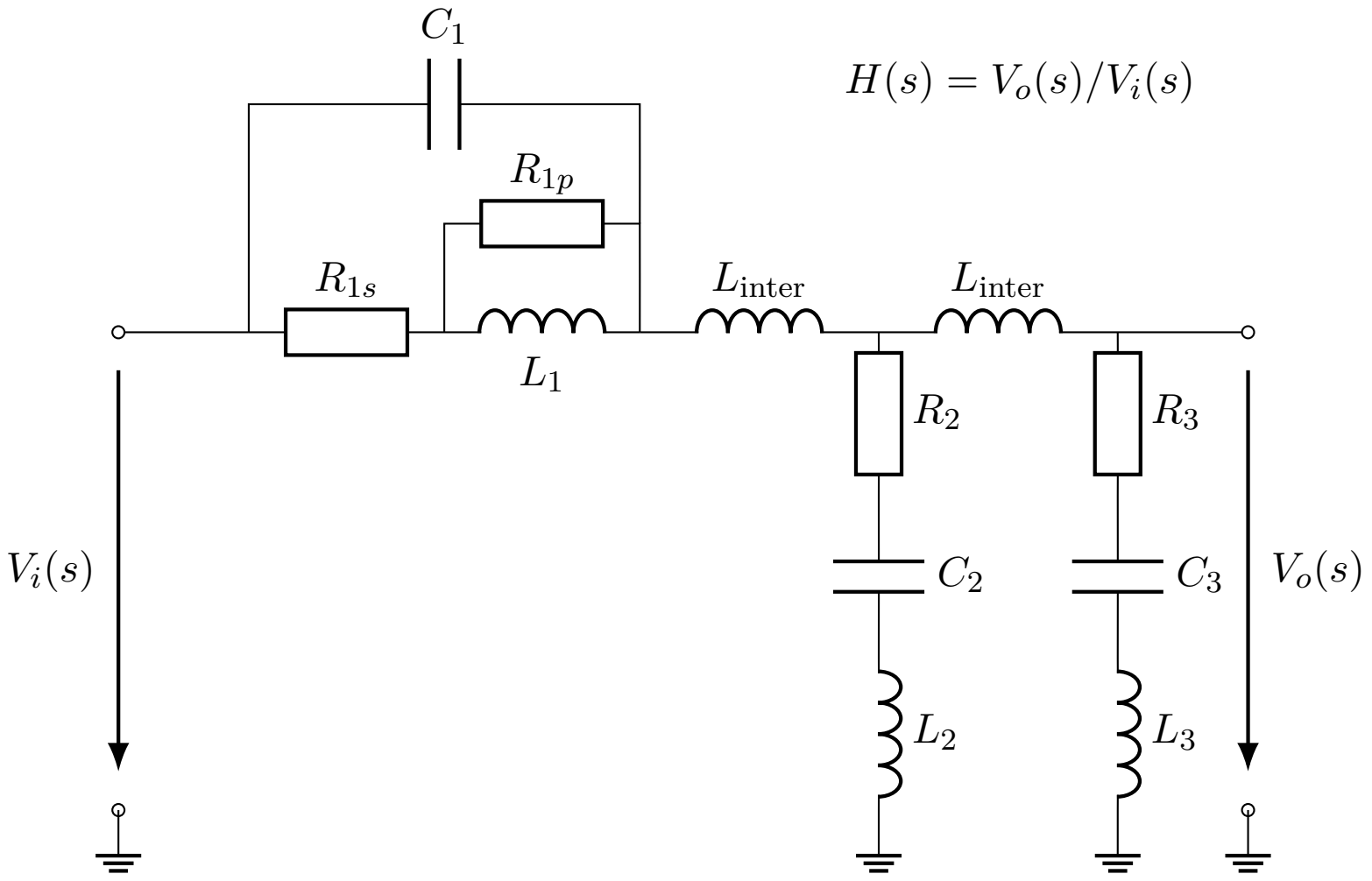
\begin{figure}[!htbp]
\centering
\begin{circuitikz}[scale=0.82, transform shape, american, european resistors]
\draw (0,0) node[ocirc]{} to[short] (1.2,0);
\draw (1.2,0) to[R, l=$R_{1s}$] (3.0,0) to[L, l_=$L_1$] (4.8,0);
\draw (3.0,0) to[short] (3.0,1.0) to[R, l=$R_{1p}$] (4.8,1.0) to[short] (4.8,0);
\draw (1.2,0) to[short] (1.2,2.1) to[C, l=$C_1$] (4.8,2.1) to[short] (4.8,1.0);
\draw (4.8,0) to[L, l=$L_{\mathrm{inter}}$] (7.0,0) to[L, l=$L_{\mathrm{inter}}$] (9.2,0) to[short] (10.4,0) node[ocirc]{};
\draw (7.0,0) to[R, l=$R_2$] (7.0,-1.5) to[C, l=$C_2$] (7.0,-3.0) to[L, l=$L_2$] (7.0,-4.4) node[ground]{};
\draw (9.2,0) to[R, l=$R_3$] (9.2,-1.5) to[C, l=$C_3$] (9.2,-3.0) to[L, l=$L_3$] (9.2,-4.4) node[ground]{};
\draw (0,-4.4) node[ocirc]{} node[ground, below]{};
\draw (10.4,-4.4) node[ocirc]{} node[ground, below]{};
\draw[-{Latex[length=2.2mm]}, thick] (0,-0.35) -- (0,-4.05) node[midway, left=2pt]{$V_i(s)$};
\draw[-{Latex[length=2.2mm]}, thick] (10.4,-0.35) -- (10.4,-4.05) node[midway, right=2pt]{$V_o(s)$};
\node at (8.3,2.3) {$H(s)=V_o(s)/V_i(s)$};
\end{circuitikz}
\caption{\gls{emi} filter test case: 
LC low-pass filter with parasitic elements, redrawn after Gsoels et al.\ \cite{gsoels2025frequency}. 
The functional elements are $L_1$, $C_2$ and $C_3$; 
$C_1$ is the inter-winding capacitance of the choke, $R_{1s}$ and $R_{1p}$ represent its copper and core losses, $L_{\mathrm{inter}}$ is the interconnect inductance, and $R_2$, $L_2$, $R_3$, $L_3$ are the equivalent series resistances and inductances of the capacitors. 
Nine element values are varied (Table~\ref{tab:filterA}).}
\label{fig:circuit}
\end{figure}

We utilize an EMI filter benchmark case, specifically a passive lumped-element low-pass filter including some high-frequency parasitics, reconstructed based on the network model proposed by Gsoels et al.~\cite{gsoels2025frequency}, shown in Figure~\ref{fig:circuit}. 

The \gls{qoi} is the voltage transfer function $H(s)=V_o(s)/V_i(s)$, where $s$ is the complex frequency. The circuit is excited by a unit-amplitude AC voltage source at the input port, so that the simulated output voltage $V_o(s)$ directly yields $H(s)$. 
$V_o$ is obtained from AC simulations of the filter in a SPICE circuit simulator at 100 points per decade, resulting in $N_f=601$ frequency points from 1\,kHz to 1\,GHz. 
Although unmodeled parasitic effects limit the physical validity of the simplified SPICE model above 10\,MHz, we go beyond this frequency to capture both main resonances. 
They are essential to form the intermediate anti-resonance in between, making this setup a well suited benchmark for the surrogate algorithm despite its high-frequency physical simplifications. 

Following the nine-dimensional parameterization in~\cite{gsoels2025frequency}, nine of the eleven elements are varied over the ranges given in Table~\ref{tab:filterA}.

\begin{table}[!htbp]
\caption{Design parameters of the test filter. 
The nine varied parameters and their ranges follow the nine-dimensional case of Gsoels et al.\ \cite{gsoels2025frequency}; 
the two remaining elements are fixed at their nominal values. 
All inductors carry a series resistance of 1\,m$\Omega$. \gls{esl} and \gls{esr} denote the equivalent series inductance and resistance of a capacitor.}
\label{tab:filterA}
\centering
\begin{tabular*}{0.8\textwidth}{@{\extracolsep{\fill}}llll@{}}
\toprule
Symbol & Range & Nominal & Role \\
\midrule
$L_1$ & 2.5--40\,\textmu H & 10\,\textmu H & nominal inductance \\
$C_1$ & 2--32\,pF & 8\,pF & inter-winding capacitance of $L_1$ \\
$C_2$ & 1.175--18.8\,\textmu F & 4.7\,\textmu F & nominal capacitance \\
$L_2$ & 8--128\,nH & 32\,nH & \gls{esl} of $C_2$ \\
$C_3$ & 25--400\,nF & 100\,nF & nominal capacitance \\
$L_3$ & 4.25--68\,nH & 17\,nH & \gls{esl} of $C_3$ \\
$L_{\mathrm{inter}}$ & 3.25--60\,nH & 15\,nH & interconnect inductance \\
$R_2$ & 5--805\,m$\Omega$ & 20\,m$\Omega$ & \gls{esr} of $C_2$ \\
$R_3$ & 12.5--200\,m$\Omega$ & 50\,m$\Omega$ & \gls{esr} of $C_3$ \\
$R_{1s}$ & fixed & 25\,m$\Omega$ & copper losses of $L_1$ \\
$R_{1p}$ & fixed & 100\,k$\Omega$ & core losses of $L_1$ \\
\bottomrule
\end{tabular*}
\end{table}

One bifurcation of a zero occurs within the given parameter space, which we use to demonstrate the effectiveness of the root coordinates of Section~\ref{sec:coordinates}. 
It belongs to the $R_2$--$C_2$--$L_2$ series branch, which connects the internal node between the two interconnect inductances to ground. 
Where the branch impedance $Z(s)=R_{\mathrm{tot}}+sL_2+1/(sC_2)$, with $R_{\mathrm{tot}}=R_2+R_{\mathrm{ser}}$ and $R_{\mathrm{ser}}=1$\,m$\Omega$, the series resistance of $L_2$, becomes zero in the complex $s$-plane, the branch short-circuits this node, so the roots of
\begin{equation}
  L_2C_2\,s^2 + R_{\mathrm{tot}}C_2\,s + 1 = 0
  \label{eq:branch_quadratic}
\end{equation}
are transmission zeros of the filter. 
The normal form of \eqref{eq:branch_quadratic} is given as
\begin{equation}
  s^2 + 2\zeta\,\omega_{\mathrm{n}} s + \omega_{\mathrm{n}}^2 = 0
  \label{eq:sos}
\end{equation}
where $\omega_{\mathrm{n}} = 2\pi f_\mathrm{n}$ is the natural angular frequency with natural frequency $f_\mathrm{n}$ and $\zeta$ the damping ratio. 
Comparing the coefficients of \eqref{eq:branch_quadratic} and \eqref{eq:sos} yields the following values for $\omega_{\mathrm{n}}$ and $\zeta$:
\begin{equation}
  \omega_{\mathrm{n}} = \frac{1}{\sqrt{L_2C_2}}, \qquad
  \zeta = \frac{R_2 + R_{\mathrm{ser}}}{2}\sqrt{\frac{C_2}{L_2}} .
  \label{eq:zeta_branch}
\end{equation}
Using \eqref{eq:sos} and \eqref{eq:zeta_branch}, we can determine the two roots of \eqref{eq:branch_quadratic}  in terms of $\zeta$ and $\omega_{\mathrm{n}}$, or alternatively in circuit parameters.
These form the zero pair of this branch. 
For $\zeta<1$ they are complex conjugate roots, while at $\zeta=1$ bifurcation occurs and they split
into two real roots, i.e., at $R_2 = 2\sqrt{L_2/C_2}-R_{\mathrm{ser}}$, which is \SI{164}{\milli\ohm} at the nominal $L_2$ and $C_2$, well inside the range of $R_2$. 
Since $L_2$ and $C_2$ vary as well, the bifurcation forms a surface in the design space, and in 397 of the 512 test designs the pair is overdamped. 
The $R_3$--$C_3$--$L_3$ branch has the same structure but reaches at most $\zeta=0.975$ and therefore does not bifurcate in the given design space.

\begin{figure}[!htbp]
\centering
\includegraphics[width=\textwidth]{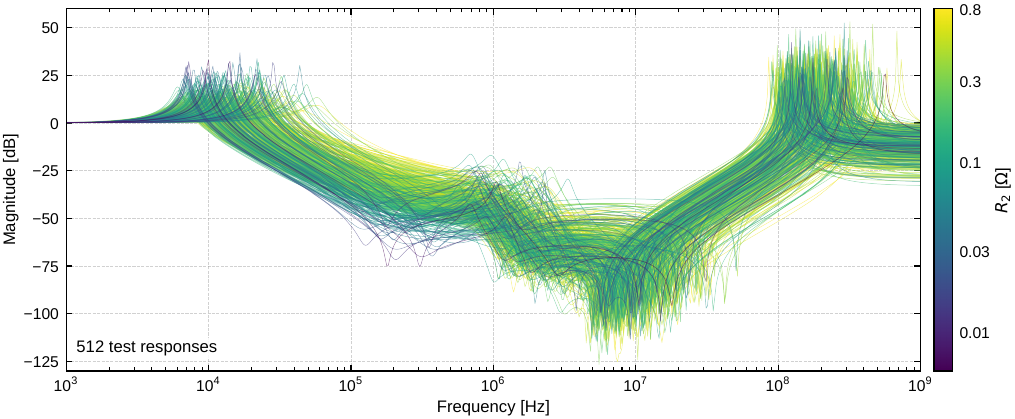}
\caption{Magnitude of the voltage transfer function $H=V_o/V_i$ of the \gls{emi} filter (Figure~\ref{fig:circuit}) for the 512 test designs, whose nine component values are drawn from a scrambled Sobol sequence over the ranges in Table~\ref{tab:filterA}. 
Each response is simulated in SPICE at 601 frequency points from 1\,kHz to 1\,GHz. 
The curves are colored by the equivalent series resistance $R_2$ of capacitor $C_2$. 
Across the design space, resonance and anti-resonance frequencies shift by more than a decade, and peak magnitudes vary by tens of decibels, illustrating the variability that the surrogate must reproduce.}
\label{fig:ensemble}
\end{figure}

As in the reference paper \cite{gsoels2025frequency}, the training design is a maximin Latin hypercube \cite{mckay2000comparison,johnson1990minimax} of 400 samples. 
The test design is a scrambled Sobol sequence \cite{owen1997monte} of 512 samples (Figure~\ref{fig:ensemble}).
For the convergence study in Section~\ref{sec:convergence}, the training sets of 16 to 2048 samples are the samples of one scrambled Sobol sequence of 2048 samples, so they are nested, and an independent scrambled Sobol sequence of 2048 further samples is the test set.

\FloatBarrier
\section{Pole--zero surrogate model}
\label{chap:pole_zero}
This section compares the rational forms of a transfer function with respect to regression errors, introduces the bifurcation-stable root coordinates and describes training and prediction of the \gls{bspzs}.
\subsection{Rational forms and their suitability for surrogate modeling}
\label{sec:rational_trans}
\begin{figure}[!htbp]
\centering
\includegraphics[width=0.49\textwidth]{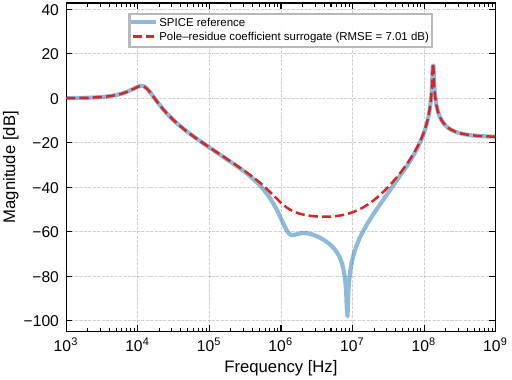}\hfill
\includegraphics[width=0.49\textwidth]{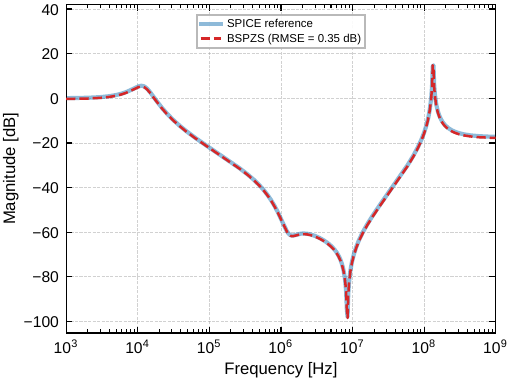}
\caption{One test response of the \gls{emi} filter (SPICE reference) and its prediction by two surrogates trained on the same 400 SPICE responses: 
left, the pole--residue coefficient surrogate, which sums partial fractions; 
right, the proposed \gls{bspzs}, which multiplies regressed pole and zero factors. 
Both reproduce the resonances at 11\,kHz and 135\,MHz, each dominated by a single partial fraction. 
The anti-resonance at 8.5\,MHz, which the partial-fraction sum forms only by cancellation, is missed on the left and placed well by the explicit zeros on the right.}
\label{fig:prs_vs_pzs}
\end{figure}

The transfer function $H(s)$ of a lumped circuit is rational, and \gls{vf} approximates the sampled frequency response by a rational function. 
Such a function can be written in different but mathematically equivalent forms: 
as the ratio of two polynomials,
\begin{equation}
  H(s) = \frac{N(s)}{D(s)}
       = \frac{b_M s^M + b_{M-1} s^{M-1} + \dots + b_0}
              {a_L s^L + a_{L-1} s^{L-1} + \dots + a_0},
  \qquad M \le L,
  \label{eq:rational}
\end{equation}
where $M$ and $L$ are the numerator and denominator polynomial degrees, respectively, and $b_0,..., b_M$ and $a_0,..., a_L$ are the polynomial coefficients, 

in the pole--zero--gain or product form,
\begin{equation}
H(s)=g\,\frac{\prod_{m=1}^{M}(s-z_m)}{\prod_{k=1}^{L}(s-p_k)},
\label{eq:pzg}
\end{equation}
where $g$ is the gain factor, $z_1,..., z_M$ are transmission zeros and $p_1,..., p_L$ are system poles, and in the pole--residue form,
\begin{equation}
H(s)=d+e\,s+\sum_{k=1}^{L}\frac{r_k}{s-p_k},
\label{eq:pr}
\end{equation}
where $r_1,..., r_L$ are residues and $d$ and $e$ constant and linear terms.
\gls{vf} \cite{gustavsen1999rational,gustavsen2006improving,deschrijver2007advancements} returns the pole--residue form, from which the other two follow algebraically. 
Despite their mathematical equivalence, the three forms differ substantially in how prediction errors propagate into the frequency response, which determines their suitability for surrogate modeling:
\begin{itemize}
    \item \textbf{Polynomial form \eqref{eq:rational}.} Gsoels et al.\ report that badly predicted coefficients are detrimental over the entire spectrum and recommend the approach only for polynomial degrees that are not too large \cite{gsoels2025frequency}. 
    The reason is that no coefficient corresponds to a single spectral feature: 
    each coefficient acts on a wide frequency range, and the response at every frequency depends on several coefficients, whose  magnitudes reach up to $10^{44}$ in this filter.

    \item \textbf{Pole--residue form \eqref{eq:pr}.} Near a pole, $s\approx p_k$, the term $r_k/(s-p_k)$ dominates the sum. 
    A resonance is therefore parameterized locally: 
    an error in $p_k$ or $r_k$ mainly distorts that peak. 
    An anti-resonance, in contrast, arises from the near-cancellation of several large terms, so a small relative error in any of them becomes a large relative error in their near-cancellation. 
    With $d=e=0$, bringing the partial fraction sum to a common denominator $D(s)=\prod_{k}(s-p_k)$ and setting the numerator zero gives
    \begin{equation}
        N(s) = \sum_{k=1}^{L} r_k \prod_{\substack{j=1 \\ j \neq k}}^{L} (s-p_j), \qquad N(z_m)=0,
        \label{eq:prs_anti}
    \end{equation}
    whose roots are the zeros $z_m$, so every zero depends on every pole and every residue. 
    A regression error in any of them shifts, damps or removes the anti-resonance (Figure~\ref{fig:prs_vs_pzs}, left).

    \item \textbf{Product form \eqref{eq:pzg}.} The roots themselves are the regression targets, so an error in one root distorts the shape only around its own feature, and the zeros are explicit, instead of resulting from a cancellation (Figure~\ref{fig:prs_vs_pzs}, right).
\end{itemize}
Since both resonances and anti-resonances shape the response, we use the product form \eqref{eq:pzg}.

\subsection{Bifurcation-stable root coordinates}
\label{sec:coordinates}
\begin{figure}[htbp]
    \centering
    \includegraphics[width=\textwidth]{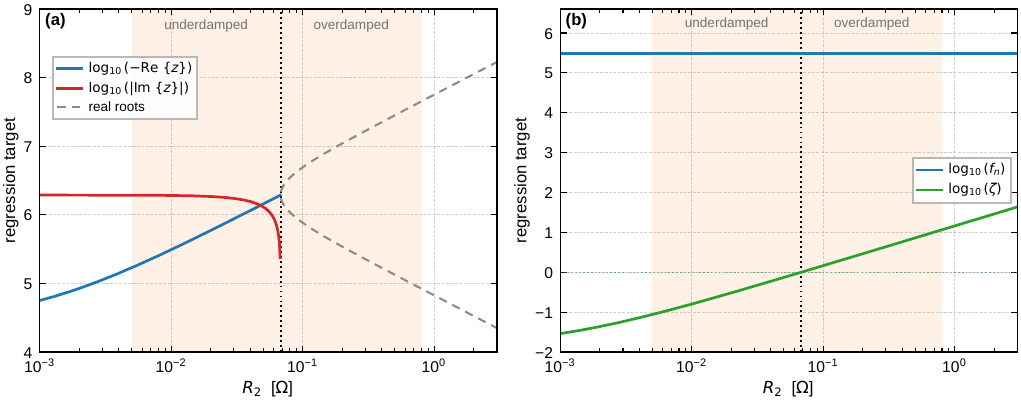}
    \caption{Transmission zeros of the $R_2$--$C_2$--$L_2$ branch of the \gls{emi} filter (Figure~\ref{fig:circuit}) while $R_2$ is swept with $C_2=\SI{14.9}{\mu\farad}$ and $L_2=\SI{17.7}{\nano\henry}$ fixed, in two parameterizations. %
    The shaded band marks the range of $R_2$ in the experiments; 
    the dotted line marks the bifurcation at damping ratio $\zeta=1$, here at $R_2=\SI{67.9}{\milli\ohm}$, where the complex-conjugate pair becomes two real zeros. 
    \textbf{(a)} In real and imaginary part, $\log_{10}(|\Imag\{z\}|)$ diverges at the bifurcation, and the two real zeros beyond it (dashed) cannot be represented by one coordinate. 
    \textbf{(b)} Natural frequency $\fn$ and damping ratio $\zeta$ pass smoothly through the bifurcation.}
    \label{fig:bifurcation}
\end{figure}

In the product form, the roots themselves are the regression targets, and their coordinates decide whether these targets vary smoothly over the design. 
A root pair (of poles or zeros) denotes the two roots of the normal form \cite{hallauer2016introduction} given in Equation~\eqref{eq:sos}.
For $\zeta<1$ the pair is under-damped and complex conjugate,
\begin{equation}
  s_{1,2} = -\zeta\,\omega_{\mathrm{n}}
            \pm \jj\,\omega_{\mathrm{n}}\sqrt{1 - \zeta^2}, \quad \forall\, \zeta < 1,
  \label{eq:complex_pair}
\end{equation}
for $\zeta\ge1$ it is overdamped and consists of two real roots,
\begin{equation}
  s_{1,2} = -\zeta\,\omega_{\mathrm{n}}
            \pm \omega_{\mathrm{n}}\sqrt{\zeta^2 - 1}, \quad \forall\, \zeta \ge 1.
  \label{eq:real_pair}
\end{equation}
Conversely, a complex pair gives
\begin{equation}
  \omega_{\mathrm{n}} = |s_1| = |s_2|, \qquad \zeta = -\frac{\Real\{s_1\}}{|s_1|} = -\frac{\Real\{s_2\}}{|s_2|},
  \label{eq:fnzeta_from_complex}
\end{equation}
and two real roots $s_1=-\alpha$, $s_2=-\beta$ with $\alpha,\beta>0$ give the geometric mean and the ratio of the arithmetic to the geometric mean,
\begin{equation}
  \omega_{\mathrm{n}} = \sqrt{\alpha\beta}, \qquad
  \zeta = \frac{\alpha + \beta}{2\sqrt{\alpha\beta}} \ge 1.
  \label{eq:fnzeta_from_real}
\end{equation}
At $\zeta=1$ the pair bifurcates: 
the two complex-conjugate roots coincide in a double real root and, as the damping grows, separate into two distinct real roots. 
In the coordinates $(\Real\{s\},\Imag\{s\})$, the imaginary part becomes zero at the bifurcation, and beyond it the common real part splits into two values. 
These regression targets are not differentiable at the bifurcation, which a regressor with a smooth prior cannot follow. 
We therefore represent every root pair by $(\fn,\zeta)$. 
The quantities $\omega_{\mathrm{n}}^2=s_1s_2$ and $2\zeta\omega_{\mathrm{n}}=- (s_1+s_2)$ are symmetric functions of the pair. 
The coefficients depend smoothly on the design parameters, so that the response surfaces of $\fn$ and $\zeta$ depend smoothly on the design parameters, also through the bifurcation (Figure~\ref{fig:bifurcation}); 
for the zero pair of the test filter, \eqref{eq:zeta_branch} gives both coordinates explicitly.

\subsection{Training and prediction}
\label{sec:training}
\begin{figure}[!htbp]
\centering
\includegraphics[width=0.8\textwidth]{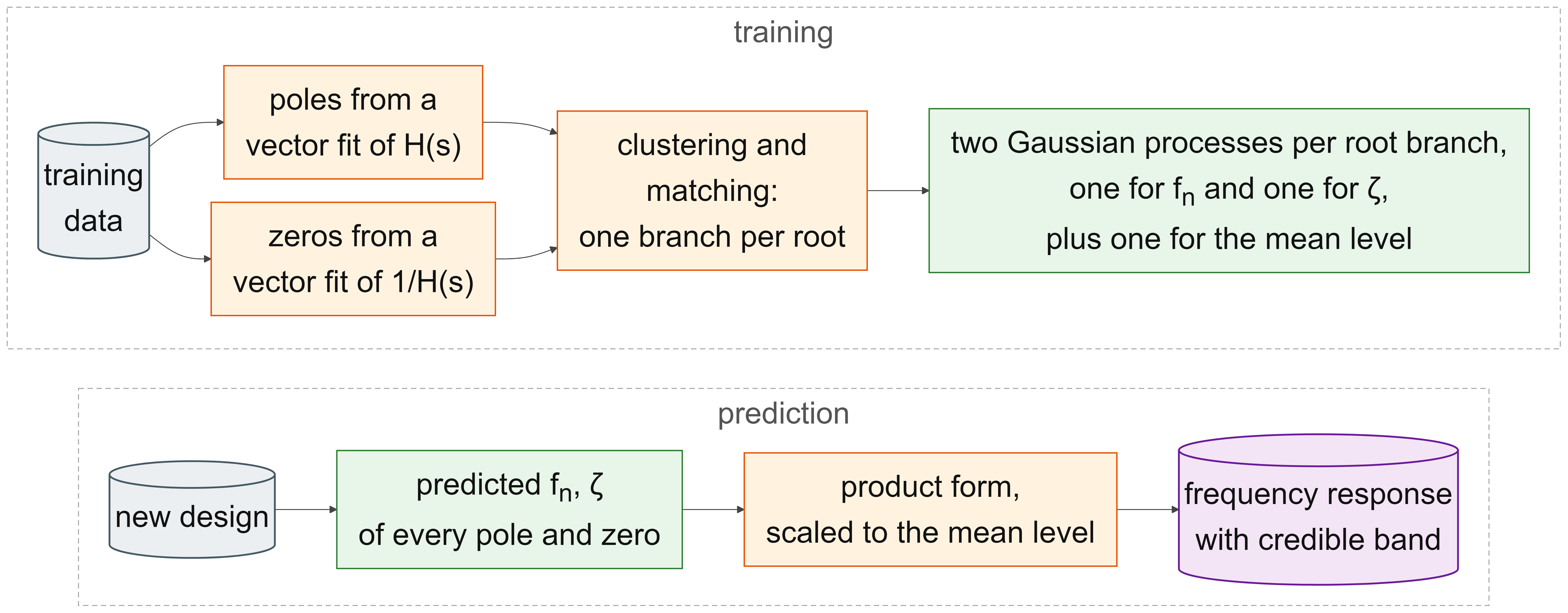}
\caption{Training (top) and prediction (bottom) of the \gls{bspzs}. 
\gls{vf} of each training response $H(s)$ and of $1/H(s)$ give its poles and zeros; 
clustering and Hungarian matching
assign them to branches, each collecting the roots of one physical mode. 
Per branch, two \glspl{gp} regress the natural frequency $\fn$ and the damping ratio $\zeta$; 
a further one regresses the mean level. 
A new design is predicted as the product form of its predicted roots, scaled to the predicted mean level, with a credible band from Monte Carlo sampling.}
\label{fig:pipeline}
\end{figure}

Figure~\ref{fig:pipeline} summarizes the methodology. 
We decompose every training response into poles and zeros (Section~\ref{sec:extraction}), group the root pairs of all samples into branches, each collecting the pairs of one physical mode with at most one pair per sample (Section~\ref{sec:association}), and regress each branch coordinate by a \gls{gp} (Section~\ref{sec:regression}). 
For a new design, the predicted coordinates are converted back to roots, multiplied into the product form and calibrated to the predicted mean level (Section~\ref{sec:gain_calibration}).

\subsubsection{Vector fitting of poles and zeros}
\label{sec:extraction}
We fit each training response by \gls{vf} as implemented in the Python package scikit-rf \cite{arsenovic2021scikit}, with a fixed number of complex pole pairs, a constant term $d$ and no proportional term ($e=0$). 
The numbers of pole and zero pairs are initially estimated from the three resonances and three anti-resonances in the band ( see Table~\ref{tab:hyper}); 
the fixed order keeps the number of roots equal across samples, as the assignment requires. 
The zeros are the poles of a second, independent \gls{vf} of $1/H$, so poles and zeros are obtained with the same algorithm. 
In addition, the residues of the fit on the inverse of the response serve as clustering features (Section~\ref{sec:association}). 

\begin{table}[!htbp]
\caption{Settings of the \gls{bspzs} on the test filter; 
$N_s$ is the number of training responses. 
Implementation: scikit-rf 1.11.0 \cite{arsenovic2021scikit}, scikit-learn 1.8.0 \cite{scikitlearn2011}.}
\label{tab:hyper}
\centering
\begin{tabular*}{\textwidth}{@{\extracolsep{\fill}}lc@{}}
\toprule
Quantity & Setting \\
\midrule
\multicolumn{2}{@{}l}{\textit{Vector fitting (forward and inverse fit)}} \\
complex pole pairs / zero pairs & 3 / 3 \\
starting poles & complex, log-spaced \\
constant / proportional term & fitted / none \\
\midrule
\multicolumn{2}{@{}l}{\textit{Association}} \\
features, standardized before clustering & $\log_{10}(\fn),\ \log_{10}(\zeta),\ \log_{10}(q)$ \\
HDBSCAN minimum cluster size & $\max(0.1N_s,5)$ \\
HDBSCAN \texttt{min\_samples}, poles / zeros & 10 / 5 \\
branch prototype & median of cluster \\
one-to-one assignment & Hungarian, Euclidean distance \\
minimum points per regressed branch & 5 \\
\midrule
\multicolumn{2}{@{}l}{\textit{Regression (branch coordinates and level $\bar M$)}} \\
kernel & Mat\'ern $\nu=5/2$, ARD, white noise \\
length-scale bounds / initial value & $[10^{-6},10^{8}]$ / 1 \\
signal-variance bounds / initial value & $[10^{-3},10^{3}]$ / 1 \\
noise-level bounds / initial value & $[10^{-8},10^{-3}]$ / $10^{-6}$ \\
targets & normalized to zero mean, unit variance \\
likelihood-optimizer restarts / seed & 5 / 42 \\
Monte Carlo draws per credible band & 400 \\
\bottomrule
\end{tabular*}
\end{table}

\subsubsection{Branch discovery and assignment}
\label{sec:association}
Every complex pair is represented by the triple
\begin{equation}
\phi=\bigl(\log_{10}(\fn),\ \log_{10}(\zeta),\ \log_{10} (q)\bigr)^{\!\top},\qquad q=|r_k|\ \text{for poles},\quad q=|r_k^{\mathrm{inv}}|\ \text{for zeros},
\label{eq:triple}
\end{equation}
with $\fn$ and $\zeta$ from \eqref{eq:fnzeta_from_complex} and $q$ the residue magnitude from the fit that produced the root, where $r_k^{\mathrm{inv}}$ is the residue of the fit of $1/H$ at the zero.
The first two coordinates are the regression targets; 
the third serves only the association, where it separates modes of similar frequency and damping. 
Logarithms are taken because each quantity spans several decades; on a linear scale, the low-frequency modes would lie so close together that the clustering would merge them.

Real roots are the halves of overdamped pairs. 
We sort them by magnitude, pair each with its neighbor and map the pair to a triple with $\zeta\ge1$ from \eqref{eq:fnzeta_from_real} and the mean of the two $\log_{10}(q)$. 
This pairing is exact as long as a sample contains at most one overdamped pair, which holds for the test filter, where only the $R_2$--$C_2$--$L_2$ zero pair bifurcates (Section~\ref{chap:test_case}). 

Separately for poles and zeros, the triples from all training samples are pooled and standardized coordinate-wise.
\gls{hdbscan} \cite{campello2015hierarchical}, in the scikit-learn implementation \cite{scikitlearn2011}, then discovers clusters in this pool using Euclidean distances. %
Each cluster indicates a physical mode and is represented by its prototype $\bmu_c$, the coordinate-wise median of its members. 
\gls{hdbscan} %
, however, assigns each root individually, so a sample can place two roots in one cluster and none in another, and roots in sparse regions are discarded as outliers. 
The prototypes are therefore used solely as assignment targets, and the roots of each sample are matched to them one-to-one by the Hungarian method \cite{kuhn1955hungarian}, with the Euclidean distance as cost.
The roots assigned to one prototype form a branch. 
This recovers the discarded roots and rules out two roots of one sample in the same branch.

\subsubsection{Gaussian Process Regression}  %
\label{sec:regression}
We regress each branch coordinate, $\log_{10}(\fn)$ and $\log_{10}(\zeta)$, by its own \gls{gp} \cite{rasmussen2006gaussian} on the vector $\bx$ of the nine design parameters, each transformed by a function $\psi$ and standardized to zero mean and unit standard deviation over the training design. 
The transformation function is applied on each vector component separately.

We use a Mat\'ern kernel of smoothness $\nu=5/2$ with \gls{ard} and an additive white-noise term. 
The hyperparameters, one length scale per input in $[10^{-6},10^{8}]$, the signal variance in $[10^{-3},10^{3}]$ and the noise variance in $[10^{-8},10^{-3}]$, all relative to standardized inputs and normalized targets, are found by maximizing the log marginal likelihood from the initial point and five random restarts.

Initially, we use the design parameters untransformed, i.e. $\psi(\bx)=\bx$, while in Section~\ref{sec:convergence} we examine logarithmically scaled design parameters $\psi(\bx)=\log_{10}(\bx)$.
This approach is motivated by the fact that we consider systems of lumped elements.
Applying a logarithmic function to the design parameters linearizes the system with respect to its inputs to some degree, facilitating model training.
To provide a simple example, we consider a single LC resonance.
Therein,
the natural frequency is linear in the logarithms of the element values, i.e.
\begin{equation}
  \log_{10} (\fn) = -\tfrac{1}{2}\log_{10} (L) - \tfrac{1}{2}\log_{10} (C)- \log_{10} (2\pi).
  \label{eq:logfn_linear}
\end{equation}
Consequently, applying a logarithmic transformation to the design parameter $\fn$ linearizes the relationship between input parameters and regression targets.
The surrogate models need to approximate a simpler input-output relationship, resulting in a higher prediction accuracy.

\subsubsection{Gain calibration}
\label{sec:gain_calibration}  %
\begin{figure}[!htbp]
\centering
\includegraphics[width=\textwidth]{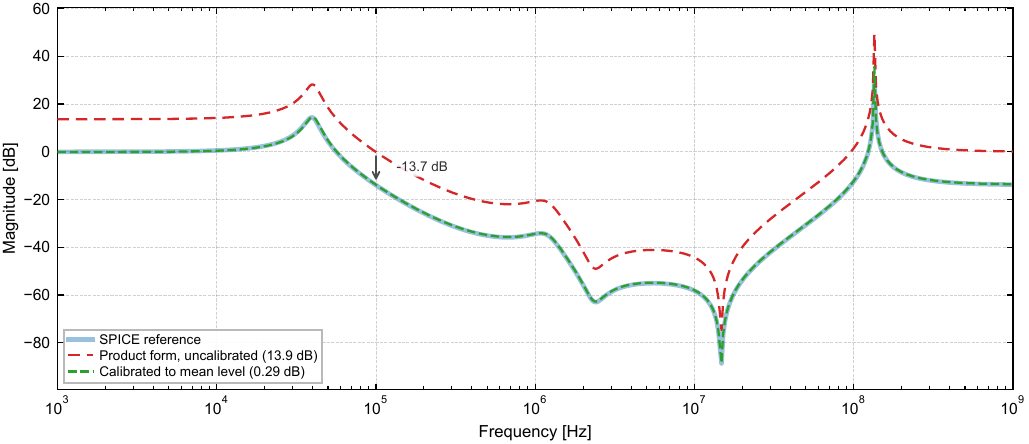}  %
\caption{Gain calibration of the \gls{bspzs}, shown on the test response of the \gls{emi} filter whose calibrated magnitude \gls{rmse} is closest to the median over the 512 test designs. 
The product of the predicted pole and zero factors places every resonance and anti-resonance correctly but lies 13.7\,dB too high, because the root factors carry no information about the gain. 
Shifting it onto the mean log-magnitude predicted by a separate \gls{gp} lowers the \gls{rmse} from 13.9 to 0.29\,dB.}
\label{fig:calib}
\end{figure}

For a new design, we convert the predicted coordinates of every branch, marked by a hat, back to roots by \eqref{eq:complex_pair} or \eqref{eq:real_pair}, depending on $\hat{\zeta}$, and multiply them into the product form \eqref{eq:pzg}. %
The roots fix the shape of the response but not its gain $g$, which enters the magnitude in decibels as an additive constant,
\begin{equation}  %
  20\log_{10}\bigl|H(\jj\omega)\bigr|
  = 20\log_{10}|g|
  + \sum_{m=1}^{M} 20\log_{10}\bigl|\jj\omega - z_m\bigr|
  - \sum_{k=1}^{L} 20\log_{10}\bigl|\jj\omega - p_k\bigr| .
  \label{eq:gain_additive}
\end{equation}
With $g=1$, the synthesized response is therefore shifted along the magnitude axis (see Figure~\ref{fig:calib}).
We remove this shift with a further \gls{gp}, with the same kernel and inputs as the branch \glspl{gp}, which predicts the mean level $\bar{M}[H]$, i.e., the magnitude in decibels of a response $H$ averaged over the $N_f$ frequencies $\omega_j$ of the grid,
\begin{equation}
  \bar{M}[H] = \frac{1}{N_f}\sum_{j=1}^{N_f} 20\log_{10}\bigl(|H(\jj\omega_j)|\bigr) .
  \label{eq:mean_mag}
\end{equation}
The product form $\tilde{H}$ of the predicted roots with $g=1$ is then shifted onto the level $\widehat{\bar{M}}(\bx)$ predicted by this \gls{gp}, which gives the calibrated prediction $\hat{H}$,
\begin{equation}
  20\log_{10}\bigl(|\hat{H}(\jj\omega)|\bigr)
  = 20\log_{10}\bigl(|\tilde{H}(\jj\omega)|\bigr) + \widehat{\bar{M}}(\bx) - \bar{M}[\tilde{H}] ,
  \label{eq:gain_calibration}
\end{equation}
so that $\bar{M}[\hat{H}] = \widehat{\bar{M}}(\bx)$.

\subsubsection{Credible bands for uncertainty quantification}  
\label{sec:bands}
The following details which uncertainties (Figs.~\ref{fig:cmp_spectra}--\ref{fig:abl_freq}) we consider for uncertainty quantification and our approximation approach.
Since the spectrum depends nonlinearly on the branch coordinates, we propagate the Gaussian predictive distributions of the \glspl{gp} to the spectrum by Monte Carlo sampling \cite{possolo2015simple}.
In each of the $N_{\mathrm{MC}}=400$ 
draws, we sample every branch coordinate and the mean level from the Gaussian predictive distribution of its \gls{gp} at the design, independently of the other \glspl{gp}, and synthesize and calibrate the response. 
The pointwise 2.5th and 97.5th percentiles of the resulting spectra form the 95\,\% credible band, whose bounds are therefore not spectra of any draw or test design. 
The band covers the regression uncertainty but not that of the \gls{vf}.

\subsection{Error metrics and reference surrogates}
\label{sec:references}
As error metric, we use the \gls{rmse} of the magnitude in decibels over the $N_f$ frequencies of one response, 
\begin{equation}
\mathrm{RMSE}=\bigl(N_f^{-1}\sum_j(\hat M_j-M_j)^2\bigr)^{1/2},
\label{eq:rmse}
\end{equation}  %
with the reference magnitude $M_j=20\log_{10}|H(\jj\omega_j)|$ and the predicted magnitude $\hat M_j$. 

It weights all levels uniformly, and a mislocated resonance or anti-resonance contributes strongly through the square. Since the difference of log-magnitudes is the logarithm of the ratio of predicted to reference magnitude, the RMSE in decibels acts as a relative error metric that prevents deep anti-resonances from being neglected. The phase $\varphi_j=\arg H(\jj\omega_j)$ follows from the complex response of the SPICE simulation or of a surrogate. 
As phase error, we use the angle difference $\Delta\varphi_j=\arg\bigl(\hat H(\jj\omega_j)\,H^{*}(\jj\omega_j)\bigr)\in(-180^\circ,180^\circ]$, where ${}^{*}$ denotes complex conjugation, i.e., the phase difference wrapped to this interval; 
the phase \gls{rmse} is its root mean square over the grid. 
We do not use \gls{fsv} \cite{duffy2006feature}, since its ratings contradicted visual comparison on this data.

We train and test the three reference surrogates on the same data as the \gls{bspzs}. 
The \gls{bspzs} and the two coefficient surrogates are rational surrogates: 
they predict a rational function \eqref{eq:rational}--\eqref{eq:pr} and thus the complex response at any frequency. 
The polynomial coefficient surrogate \cite{gsoels2025frequency}, which we reimplemented, regresses the numerator and denominator coefficients of \eqref{eq:rational}. 
We run it with the Mat\'ern \gls{ard} kernel of the \gls{bspzs} instead of the isotropic squared-exponential kernel of its publication, which lowers its mean \gls{rmse} on the test filter by a factor of 1.5. 
The pole--residue coefficient surrogate \cite{klaedtke2026pole}, likewise reimplemented, fits one real pole in addition to three complex pole pairs, which lowers its mean \gls{rmse} from 8.71 to 7.76\,dB. 
It clusters the complex poles with \gls{hdbscan} in the space of $\log_{10}(-\Real\{p\})$, $\log_{10}(\Imag\{p\})$ and $\log_{10}(|r|)$, assigns them to the clusters by the one-to-one matching of Section~\ref{sec:association}, and regresses poles and residues per branch with \glspl{gp}. 
Matching and \glspl{gp} replace the direct cluster assignment and the polynomial chaos expansions of its publication.
\gls{wbk} \cite{rezende2024wideband} regresses a vector-valued output, here the magnitude in decibels at all frequency points, jointly with one correlation function over the design space, shared by all points; 
a prediction is thus a weighted sum of the training responses, with weights given by the correlations between the new and the training designs. 
We use a reimplementation of the original Julia code \cite{rezende2025avk} and normalize its inputs to $[0,1]$.
None of the surrogates in Sections~\ref{sec:comp} and~\ref{sec:stepwise} receives the logarithmic input transformation, which Section~\ref{sec:convergence} grants to all three rational surrogates.

\FloatBarrier
\section{Results}
\label{chap:results}
\subsection{Comparison with the reference surrogates}
\label{sec:comp}
\begin{figure}[!htbp]
\centering
\includegraphics[width=\textwidth]{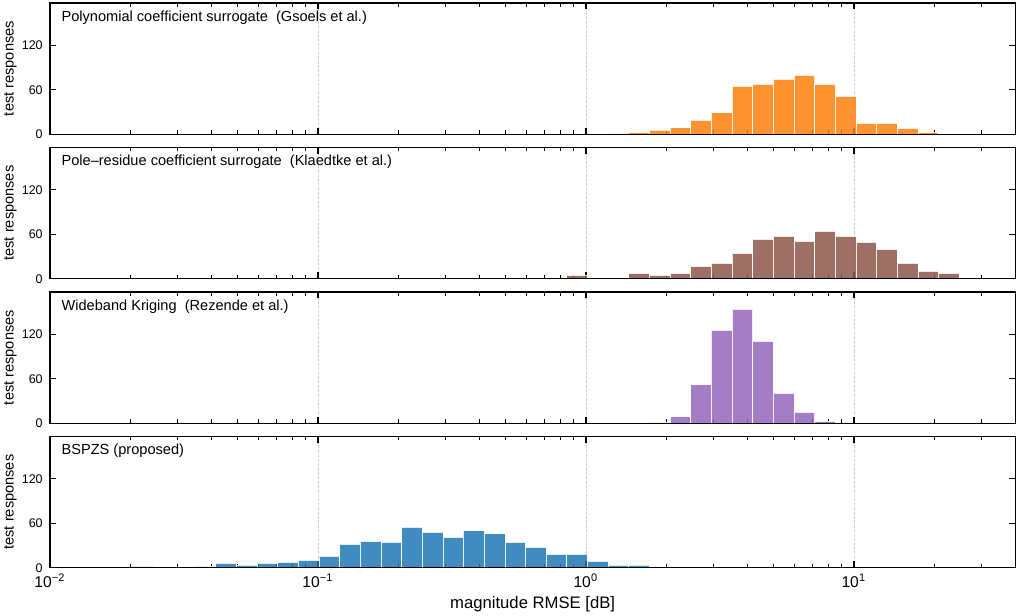}
\caption{Histograms of the magnitude \gls{rmse} of the four surrogates of the \gls{emi} filter, one value per test design (512 designs), on common axes: 
the polynomial coefficient surrogate, 
the pole--residue coefficient surrogate, 
Wideband Kriging and the proposed \gls{bspzs}, 
all trained on the same 400 SPICE responses. 
The median \gls{rmse} of the \gls{bspzs} is 13 to 24 times lower than those of the references. 
Quartiles and means are listed in Table~\ref{tab:comparison}.
}
\label{fig:cmp_hist}
\end{figure}

\begin{figure}[!htbp]
\centering
\includegraphics[width=\textwidth]{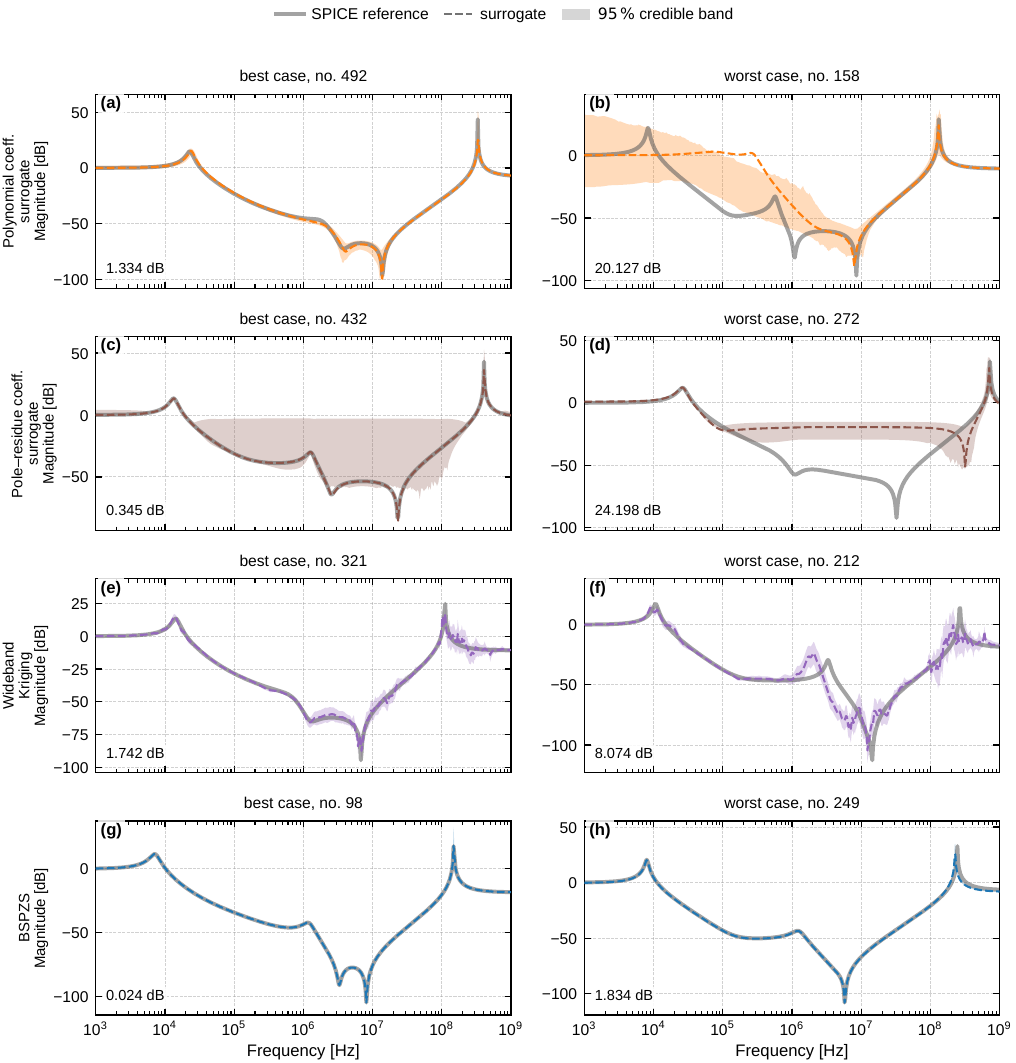}
\caption{Best (left) and worst (right) magnitude prediction of the four surrogates of the \gls{emi} filter among 512 test designs, ranked by magnitude \gls{rmse}, (number in each panel); 
all are trained on the same 400 SPICE responses. 
The shading is the pointwise 95\,\% credibility %
interval; 
for the \gls{bspzs} it is narrower than the line and not visible except close to the sharp resonance above 100\,MHz.
}
\label{fig:cmp_spectra}
\end{figure}

Table~\ref{tab:comparison} compares the magnitude \gls{rmse} of the four surrogates, all trained on the same 400 responses and tested on the same 512 responses, as described in Section~\ref{chap:test_case}. 
The mean \gls{rmse} of the \gls{bspzs}, 0.367\,dB, is lower by a factor of 11 than that of \gls{wbk}, 17 than that of the polynomial and 21 than that of the pole--residue coefficient surrogate. 
Its upper quartile lies below the lower quartile of every reference by a factor of 7 to 10, and its largest \gls{rmse} is lower than that of \gls{wbk} by a factor of 4.4 and than those of the coefficient surrogates by 11 and 13, so the distributions overlap only in their tails (Figure~\ref{fig:cmp_hist}).
\begin{table}[!htbp]
\caption{Magnitude \gls{rmse} in dB over the 512 test responses; 
Q1 and Q3 are the lower and upper quartiles. 
All four surrogates are trained on the same 400 responses and receive the design parameters untransformed. 
In each column, green marks the best and red the worst value.
}
\label{tab:comparison}
\centering
\begin{tabular*}{\textwidth}{@{\extracolsep{\fill}}lrrrrrr@{}}
\toprule
Method & min & Q1 & median & Q3 & max & mean \\
\midrule
Polynomial coefficient surrogate \cite{gsoels2025frequency} & 1.334 & 4.158 & 5.810 & 7.589 & 20.127 & 6.206 \\
Pole--residue coefficient surrogate \cite{klaedtke2026pole} & 0.345 & \cbad 4.601 & \cbad 7.000 & \cbad 10.136 & \cbad 24.198 & \cbad 7.763 \\
Wideband Kriging \cite{rezende2024wideband} & \cbad 1.742 & 3.281 & 3.790 & 4.398 & 8.074 & 3.906 \\
BSPZS (proposed) & \cgood\textbf{0.024} & \cgood\textbf{0.176} & \cgood\textbf{0.289} & \cgood\textbf{0.471} & \cgood\textbf{1.834} & \cgood\textbf{0.367} \\
\bottomrule
\end{tabular*}
\end{table}
Figure~\ref{fig:cmp_spectra} shows the best and worst prediction of each surrogate. 
Each reference surrogate fails in a different way. 
\gls{wbk} is rough over the whole band and misses the extrema, but is more accurate where the spectrum has a constant slope. %
The polynomial coefficient surrogate fails from the first resonance to about 10\,MHz and is accurate above. %
For $s\to0$, its response tends to $b_0/a_0$ and depends mainly on the low-order coefficients of \eqref{eq:rational}, which vary over three to four decades across the designs. 
The pole--residue coefficient surrogate reproduces the two strong resonances well, at each of which a single term of the partial-fraction sum dominates, but fails at the anti-resonances, which must emerge from the cancellation \eqref{eq:prs_anti}.  %

\begin{figure}[!htbp]
\centering
\includegraphics[width=0.8\textwidth]{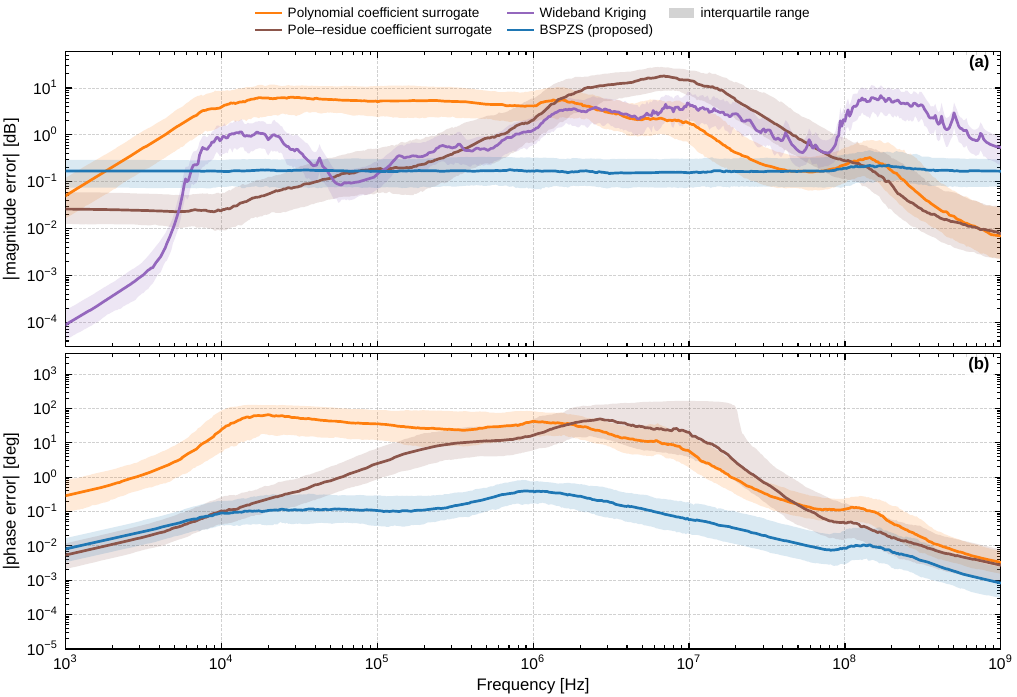}
\caption{Absolute (a) magnitude and (b) phase error of the four surrogates of the \gls{emi} filter over frequency:
median (line) and interquartile range (tube) over 512 test designs, all surrogates trained on the same 400 SPICE responses. 
The phase error is the angle difference to the reference, wrapped to $(-180^\circ,180^\circ]$. 
\gls{bspzs}: 
proposed bifurcation-stable pole--zero surrogate; 
its median magnitude error stays between 0.15 and 0.22\,dB over the whole band. 
Wideband Kriging regresses the magnitude only and is absent from (b).
}
\label{fig:cmp_freq}
\end{figure}

\begin{figure}[!htbp]
\centering
\includegraphics[width=0.8\textwidth]{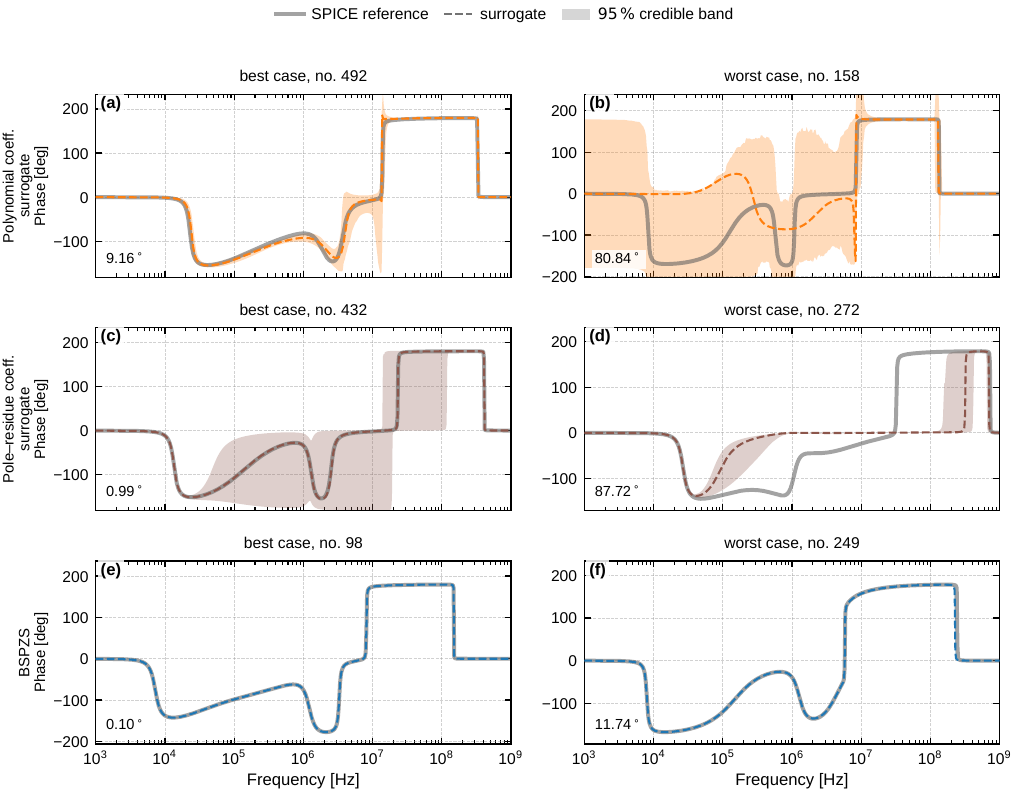}
\caption{Phase at the best (left) and worst (right) test responses of Figure~\ref{fig:cmp_spectra}, ranked by magnitude \gls{rmse} among 512 test designs, for three surrogates of the \gls{emi} filter trained on the same 400 SPICE responses. 
Each surrogate is drawn as the reference phase plus its phase error, the angle difference to the reference, wrapped to $(-180^\circ,180^\circ]$; 
the number in each panel is the \gls{rmse}, the shading its pointwise 95\,\% credible interval. 
Wideband Kriging regresses the magnitude only and is absent.
}
\label{fig:cmp_phase}
\end{figure}

Resolved over frequency (Figure~\ref{fig:cmp_freq}), the median absolute magnitude error of the \gls{bspzs} stays between 0.15 and 0.22\,dB at all 601 points and does not rise at the extrema. The errors of the references peak at 6.9\,dB (\gls{wbk}, at 170\,MHz), 6.3\,dB (polynomial, at 29\,kHz) and 18.1\,dB (pole--residue, at the anti-resonances near 6.9\,MHz).  %
The median absolute phase error of the \gls{bspzs} stays below $0.4^\circ$ over the whole band, whereas those of the references peak at $66^\circ$ (polynomial, at 20\,kHz) and $50^\circ$ (pole--residue, at 2.7\,MHz), in the same frequency ranges as their magnitude errors (Figures~\ref{fig:cmp_freq} and~\ref{fig:cmp_phase}); \gls{wbk} regresses the magnitude only. 

\FloatBarrier

\subsection{Stepwise study of the two extensions}
\label{sec:stepwise}
To attribute the improvement to the two extensions, we add them one at a time to the pole--residue baseline (Table~\ref{tab:ablation}). 
S1 is the pole--residue coefficient surrogate of Table~\ref{tab:comparison}. 
S2 replaces the partial-fraction sum by the product form with explicit zeros and the calibration to the mean level. 
S3 additionally represents the roots in $(\fn,\zeta)$ and is the \gls{bspzs} of Table~\ref{tab:comparison}. 
All three steps assign the roots by \gls{hdbscan} and one-to-one matching and use untransformed inputs, each differs from its predecessor in a single extension only.
\begin{table}[!htbp]
\caption{Stepwise study: 
magnitude \gls{rmse} in dB over the 512 test responses. S1 and S3 are the pole--residue coefficient surrogate and the \gls{bspzs} of Table~\ref{tab:comparison}.
}
\label{tab:ablation}
\centering
\begin{tabular*}{0.92\textwidth}{@{\extracolsep{\fill}}llrrrrrr@{}}
\toprule
 & Configuration & min & Q1 & median & Q3 & max & mean \\
\midrule
S1 & pole--residue form & 0.345 & 4.601 & 7.000 & 10.136 & 24.198 & 7.763 \\
S2 & $+$ explicit zeros & 0.117 & 1.942 & 4.580 & 6.625 & 13.310 & 4.592 \\
S3 & $+$ $(\fn,\zeta)$ targets & \textbf{0.024} & \textbf{0.176} & \textbf{0.289} & \textbf{0.471} & \textbf{1.834} & \textbf{0.367} \\
\bottomrule
\end{tabular*}
\end{table}

\begin{figure}[!htbp]
\centering
\includegraphics[width=0.8\textwidth]{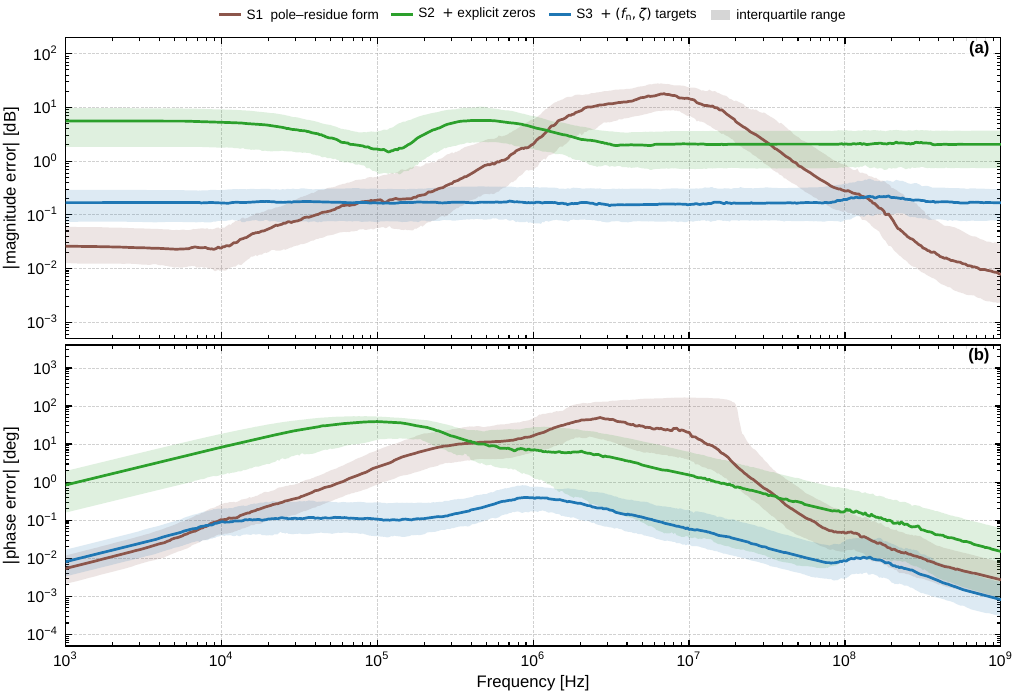}  %
\caption{Stepwise study on the \gls{emi} filter: 
absolute (a) magnitude and (b) phase error over frequency, median (line) and interquartile range (tube) over 512 test designs; 
all steps are trained on the same 400 SPICE responses, and the phase error is the angle difference to the reference, wrapped to $(-180^\circ,180^\circ]$. 
S1 is the pole--residue coefficient surrogate, S2 adds explicit zeros, and S3 additionally regresses natural frequency and damping ratio $(\fn,\zeta)$ and is the proposed \gls{bspzs}. 
The explicit zeros remove the 18\,dB error of S1 at the anti-resonances near 7\,MHz; 
the $(\fn,\zeta)$ coordinates remove the level offset of S2 caused by the overdamped $R_2$ zero pair.
}
\label{fig:abl_freq}
\end{figure}

Explicit zeros lower the mean \gls{rmse} from 7.76 to 4.59\,dB, a factor of 1.7, by removing the failure of S1 at the anti-resonances, where its median absolute error peaks at 18.1\,dB at 6.9\,MHz (Figure~\ref{fig:abl_freq}).
Below 1\,MHz and above 30\,MHz, however, the median absolute error of S2 exceeds that of S1. 
The cause is the zero pair, which is overdamped in 397 of the 512 test designs and in 310 of the 400 training designs (Section~\ref{chap:test_case}). 
S2 represents a pair by the real and imaginary part of one of its complex roots, so the two real zeros of an overdamped pair are dropped, and the GPs of this branch learn from the 90 underdamped training designs only. 
For an overdamped design, they predict a complex pair whose natural frequency is too high. 
Since the zero factor $s^2+2\zeta\omega_{\mathrm{n}}s+\omega_{\mathrm{n}}^2$ tends to $\omega_{\mathrm{n}}^2$ for $s\to0$, the product form is then too high at low frequencies, and the calibration to the mean level compensates this by lowering the whole response. 
In the median over the overdamped designs, S2 therefore lies too high below 30\,kHz and too low above, which Figure~\ref{fig:abl_freq} shows as a level offset; 
over the underdamped designs. 
The $(\fn,\zeta)$ coordinates of S3 remove this failure, lower the mean \gls{rmse} by a further factor of 12.5 and keep the median absolute error of S3 between 0.15 and 0.22\,dB over the whole band. 
Together, the two extensions lower the mean \gls{rmse} by a factor of 21.

\begin{figure}[!htbp]
\centering
\includegraphics[width=\textwidth]{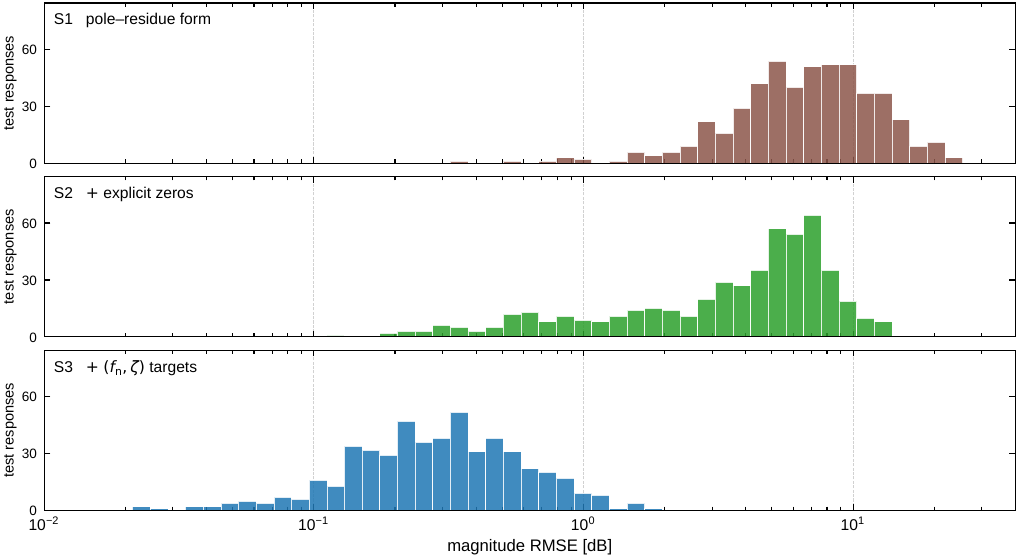}  %
\caption{Stepwise study on the \gls{emi} filter: 
histograms of the magnitude \gls{rmse}, one value per test design (512 designs), on common axes; 
all steps are trained on the same 400 SPICE responses. 
S1 is the pole--residue coefficient surrogate, S2 adds explicit zeros, and S3 additionally regresses natural frequency and damping ratio $(\fn,\zeta)$ and is the proposed \gls{bspzs}. 
Explicit zeros cut the upper tail; 
the $(\fn,\zeta)$ coordinates shift the bulk of the distribution by more than a decade. 
Quartiles and means are listed in Table~\ref{tab:ablation}.
}
\label{fig:abl_hist}
\end{figure}

In the distributions (Figure~\ref{fig:abl_hist}), explicit zeros lower the median \gls{rmse} from 7.00 to 4.58\,dB and the largest \gls{rmse} from 24.2 to 13.3\,dB. 
The $(\fn,\zeta)$ coordinates then lower the median \gls{rmse} by more than a decade to 0.289\,dB and place the upper quartile of S3 a factor of 4 below the lower quartile of S2.
\FloatBarrier

\subsection{Convergence study}
\label{sec:convergence}
\begin{figure}[!htbp]
\centering
\includegraphics[width=\textwidth]{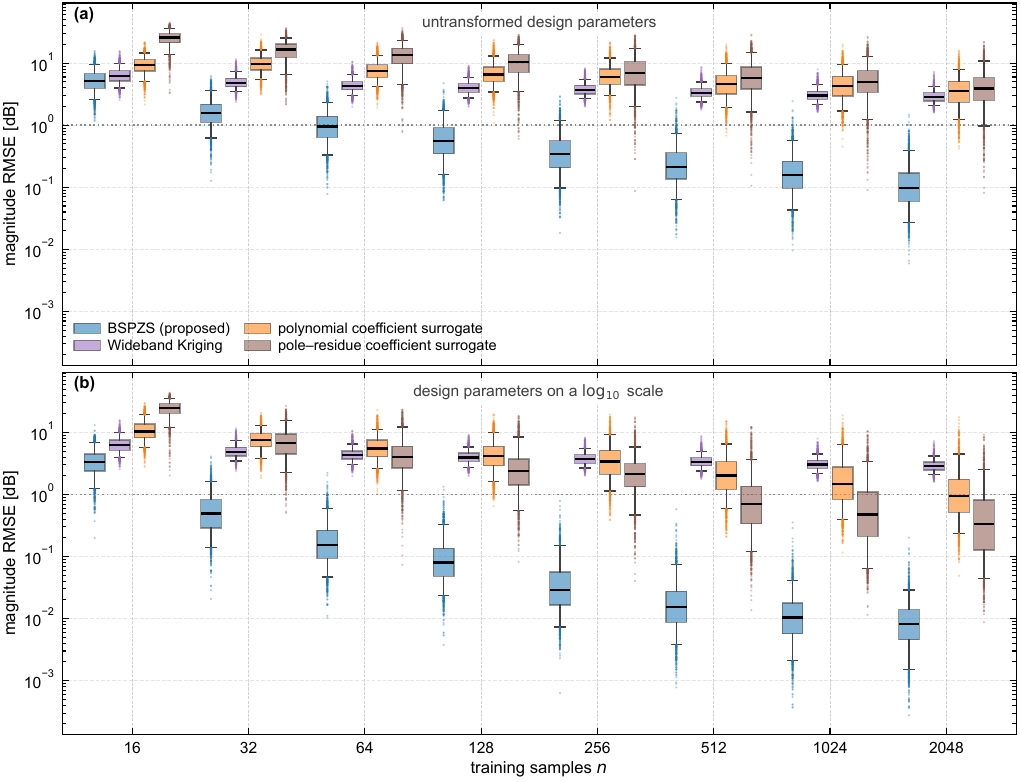}  %
\caption{Convergence on the \gls{emi} filter: 
magnitude \gls{rmse} over 2048 test designs against the number of training responses for \gls{wbk}, the polynomial and the pole--residue coefficient surrogates, and the proposed \gls{bspzs}. 
Boxes give the quartiles, whiskers the 5th and 95th percentiles, dots the test designs beyond them; 
the dotted line marks 1\,dB. 
All surrogates see identical training and test sets. 
(a) Untransformed design parameters; 
(b) their decadic logarithms as inputs. 
\gls{wbk} normalizes its inputs to $[0,1]$ in both cases and is the same in both panels. 
From 32 samples on, the transformation lowers the median \gls{rmse} of the polynomial and pole--residue coefficient surrogates and the \gls{bspzs}; the \gls{bspzs} has the lowest median \gls{rmse} at every sample size.
}
\label{fig:conv}
\end{figure}

Figure~\ref{fig:conv} and Table~\ref{tab:conv} show the median \gls{rmse} of the four surrogates against the number of training samples (Section~\ref{chap:test_case}). 
In panel (a), the rational surrogates receive the design parameters untransformed, as in the preceding sections; 
in panel (b), their decadic logarithms (Section~\ref{sec:regression}). 
\gls{wbk} normalizes its inputs to $[0,1]$ in both cases.
\begin{table}[!htbp]
\caption{Median magnitude \gls{rmse} in dB against the number of training responses $N_s$, 2048 test responses. 
Left block: 
untransformed design parameters, as in the preceding sections. 
Right block: 
the same runs with the decadic logarithms of the parameters as inputs. 
\gls{wbk} normalizes its inputs to $[0,1]$ in either case and appears once. 
In each row, green marks the best and red the worst value within each block.
}
\label{tab:conv}
\centering
\small\setlength{\tabcolsep}{4pt}%
\begin{tabular*}{\textwidth}{@{\extracolsep{\fill}}rrrrrrrr@{}}
\toprule
 & & \multicolumn{3}{c}{untransformed inputs} & \multicolumn{3}{c}{$\log_{10}$ inputs} \\
\cmidrule(lr){3-5}\cmidrule(lr){6-8}
$N_s$ & WBK & \shortstack[r]{Polyn.\\coeff.} & \shortstack[r]{Pole--res.\\coeff.} & BSPZS & \shortstack[r]{Polyn.\\coeff.} & \shortstack[r]{Pole--res.\\coeff.} & BSPZS \\
\midrule
16 & 6.223 & 9.414 & \cbad 25.914 & \cgood\textbf{5.133} & 10.378 & \cbad 24.988 & \cgood\textbf{3.335} \\
32 & 4.845 & 9.697 & \cbad 16.586 & \cgood\textbf{1.585} & \cbad 7.503 & 6.709 & \cgood\textbf{0.493} \\
64 & 4.323 & 7.530 & \cbad 13.450 & \cgood\textbf{0.960} & \cbad 5.491 & 3.997 & \cgood\textbf{0.154} \\
128 & 3.944 & 6.606 & \cbad 10.402 & \cgood\textbf{0.565} & \cbad 4.166 & 2.377 & \cgood\textbf{0.080} \\
256 & 3.743 & 6.066 & \cbad 7.007 & \cgood\textbf{0.347} & \cbad 3.387 & 2.125 & \cgood\textbf{0.029} \\
512 & 3.346 & 4.597 & \cbad 5.778 & \cgood\textbf{0.214} & \cbad 2.020 & 0.704 & \cgood\textbf{0.015} \\
1024 & 3.030 & 4.343 & \cbad 4.999 & \cgood\textbf{0.157} & \cbad 1.484 & 0.474 & \cgood\textbf{0.010} \\
2048 & 2.842 & 3.576 & \cbad 3.905 & \cgood\textbf{0.097} & \cbad 0.952 & 0.334 & \cgood\textbf{0.008} \\
\bottomrule
\end{tabular*}
\end{table}

With untransformed inputs, the median \gls{rmse} of the \gls{bspzs} falls monotonically from 5.13\,dB at 16 samples to 0.097\,dB at 2048, a factor of 53, whereas \gls{wbk}, the polynomial and the pole--residue coefficient surrogate improve by factors of only 2.2, 2.6 and 6.6. With 32 training responses, the \gls{bspzs} reaches a median \gls{rmse} of 1.59\,dB, below that of every reference with 2048 (2.84, 3.58 and 3.91\,dB), which saves at least a factor of 64 in simulations.

From 32 samples on, the logarithmic transformation lowers the median \gls{rmse} of all three rational surrogates, at 2048 samples by factors of 3.8 (polynomial), 11.7 (pole--residue) and 12 (\gls{bspzs}), and the pole--residue coefficient surrogate overtakes the polynomial one. 
For the \gls{bspzs}, the improvement grows from a factor of 1.5 at 16 samples to 15 at 1024, so that 64 transformed samples reach the median \gls{rmse} of 1024 untransformed ones. 
Even untransformed, the \gls{bspzs} has a lower median \gls{rmse} at every sample size than every reference with transformed inputs. 
The transformation helps all three rational surrogates. 
For three-dimensional field solutions with different design parameters, such as\ geometric ones, no comparable effect can be expected. 
We therefore report the transformation separately, so that the comparison and the stepwise study rest on the two extensions alone.
\FloatBarrier
\subsection{Computational cost}
\label{sec:cost}
Table~\ref{tab:cost} lists training and prediction times, measured as wall-clock times of one run using an Intel Core i7-7600U processor; 
a prediction time is the median of 50 predictions of one complete response after three warm-up calls. 
The GP fit dominates the training of all four surrogates;  %
decomposition and assignment take 11.1 of the 235.9\,s of the \gls{bspzs}. 
The pole--residue coefficient surrogate requires the most regressors, twenty: 
five per complex branch (real and imaginary part of the pole, residue magnitude, residue phase as a cosine--sine pair) and five for the constant term and the real pole. 
A prediction takes 2.5 to 3.9\,ms for the rational surrogates and 0.23\,ms for \gls{wbk}, whose prediction is a single weighted sum of the training responses. 
Since \gls{wbk} regresses every frequency point, however, its training and prediction costs grow with the number of frequency points.
\begin{table}[!htbp]
\caption{Training and prediction cost with untransformed design parameters, 400 training responses on 601 frequency points; 
wall-clock times of one run using an Intel Core i7-7600U processor. 
Decomposition is vector fitting, assignment is clustering and matching; \gls{wbk} has neither. 
A prediction is one complete response, median of 50 evaluations.
}
\label{tab:cost}
\centering
\setlength{\tabcolsep}{3pt}%
\begin{tabular*}{\textwidth}{@{\extracolsep{\fill}}lrrrrrr@{}}
\toprule
 & \multicolumn{4}{c}{training [s]} & regres- & prediction \\
\cmidrule(lr){2-5}
Method & decomposition & assignment & GP fit & total & sors & [ms] \\
\midrule
BSPZS (proposed) & 10.1 & 1.0 & 224.7 & 235.9 & 13 & 2.76 \\
Pole--residue coefficient surrogate & 3.8 & 0.1 & 356.8 & 360.7 & 20 & 3.88 \\
Polynomial coefficient surrogate & 4.1 & --- & 180.8 & 185.0 & 13 & 2.48 \\
Wideband Kriging & --- & --- & 198.5 & 198.5 & 1 & 0.23 \\
\bottomrule
\end{tabular*}
\end{table}

\FloatBarrier
\section{Conclusion}
\label{chap:conclusion}
This paper presents the \gls{bspzs} for resonant frequency responses and validates it on an \gls{emi} filter.
The \gls{bspzs} builds on the pole--residue coefficient surrogate of Klaedtke et al.~\cite{klaedtke2026pole}, which therefore serves as the baseline, and extends it in two ways. 
Explicit zeros from a vector fit of the inverse response remove the cancellation on which anti-resonances depend in the pole--residue form, and natural frequency and damping ratio keep the regression targets smooth through the bifurcation of a complex pair into two real roots, which occurs in three quarters of the test designs. 
Trained on 400 responses, the \gls{bspzs} reaches a mean magnitude \gls{rmse} of 0.367\,dB on 512 test designs, lower by factors of 11, 17 and 21 than those of \gls{wbk}, a polynomial coefficient surrogate and a pole--residue coefficient surrogate trained on the same data. 
As the stepwise study shows, the factor of 21 over the baseline stems from the two extensions. With 32 training responses, the median \gls{rmse} of the \gls{bspzs} is lower than that of every reference trained on 2048. 
A logarithmic transformation of the element values lowers it by up to a further factor of 15; 
for SPICE-simulated circuits, whose design parameters are element values, this transformation is a simple extension that combines readily with the \gls{bspzs}.

For practical engineering, these properties directly enable faster simulations and early risk identification. 
Since the \gls{bspzs} operates purely on sampled responses, requiring at least 64 times fewer training simulations is expected to carry over directly to expensive three-dimensional field solvers, while millisecond evaluations and built-in credible bands make statistical tolerance and \gls{uq} studies tractable. 
Accurately resolving shifting resonances, anti-resonances, and overdamped transitions allows engineers to detect compliance risks early and supports first-time-right filter designs.

Three methodological limitations remain to be addressed in future work: 
the numbers of pole and zero pairs must be estimated beforehand and are fixed for all samples in the matching process, right-half-plane zeros of non-minimum-phase systems are reflected into the left half-plane during inverse fitting, and the clustering-based mode association guarantees geometric consistency without strictly guaranteeing physical mode tracking. 

Addressing adaptive model orders and demonstrating the \gls{bspzs} within a 3D full-wave \gls{emc} optimization workflow are natural next steps.

\section*{Author contributions}
J.O.: conceptualization, methodology, software, investigation, validation, visualization, writing --- original draft. M.T.: conceptualization, methodology, supervision, writing -- review and editing A.K.: conceptualization, methodology, resources, supervision, writing -- review and editing. Y.S.: conceptualization, resources, supervision, writing-- review and editing.

All authors have read and agreed to the published version of the manuscript.

\section*{Acknowledgments} 
This work is partially supported by the Graduate School of Computational Engineering at Technische Universität Darmstadt.

\section*{Conflict of interest}
The authors declare no conflict of interest.

\section*{Data availability statement}
The data that support the findings of this study are available from the corresponding author upon reasonable request. 
The complete model specification and algorithmic procedures are detailed within the manuscript.

\renewcommand{\bibnumfmt}[1]{#1.}
\bibliographystyle{ama}
\bibliography{refs}

\end{document}